\documentclass[letterpaper,journal]{IEEEtran}
\usepackage[T1]{fontenc}
\usepackage[utf8]{inputenc}
\usepackage{amsmath,amsfonts,amssymb}
\usepackage{algorithmic}
\usepackage{algorithm}
\usepackage{array}
\usepackage[caption=false,font=normalsize,labelfont=sf,textfont=sf]{subfig}
\usepackage{textcomp}
\usepackage{stfloats}
\usepackage{url}
\usepackage{graphicx}
\usepackage{cite}
\graphicspath{{figs/en/}}
\newcommand{\FCA}{\mathcal{F}_{\mathrm{SRNL}\text{-}\mathrm{CA}}}

\makeatletter
\renewcommand{\Huge}{\@setfontsize{\Huge}{24}{28pt}}
\makeatother

\begin{document}

\title{SRNLJSCC: Adaptive Deep Joint Source-Channel Coding with Self-Referential Nested Learning}

\author{Zhuoya Jia%

\thanks{This work has been submitted to the IEEE for possible publication.
Copyright may be transferred without notice, after which this version may no
longer be accessible.}}

\markboth{Preprint}{Preprint}

\maketitle

\begin{abstract}
Joint source-channel coding (JSCC) merges source coding and channel coding into a single neural network and improves the efficiency of wireless transmission by exploiting the semantic features of the data, which makes it a key technique of semantic communications. Its practical deployment is constrained jointly by computational overhead and the number of parameters, both of which are determined mainly by the network structure and by the channel adaptation mechanism: encoders built from convolutional networks are limited by their intrinsic receptive field; encoders built from vision transformers achieve better reconstruction quality but incur correspondingly higher computation and parameter cost; and the modules added to inject channel state information further enlarge the model. To address these issues, this paper proposes SRNLJSCC. Structurally, self-referential nested learning (SRNL) is adopted as the sequence operator, and the encoder and decoder are built from SRNL-CA blocks (SRNL with channel adaptation) in a multi-stage structure whose resolution decreases stage by stage. The operator takes matrix memories as its state, and the key, value, update step size and retention factor are each generated from its own memory, so that the stored content and the rule that updates it evolve together. For channel adaptation, an additive memory injection of channel state information (CSI-AMI) is proposed: the channel state information is written into the entry of every chunk of the matrix memories with learnable coefficients; the channel condition thus reaches the key, value and readout through the generation path of the operator itself, and no adaptation module has to be added. The decay rate across chunks is analyzed, and the refresh interval of the channel state information writes is determined from it. Experiments on CelebA show that, under the same channel bandwidth ratio, SRNLJSCC attains higher peak signal-to-noise ratio (PSNR) and multi-scale structural similarity (MSSSIM) than MambaJSCC, whose sequence operator is a generalized state space model, and than SwinJSCC with adaptive modules over the 1--20 dB test range, while its learned perceptual image patch similarity (LPIPS) is comparable to the former and better than the latter; at 20 dB the PSNR gain over MambaJSCC is $0.71$ dB, and the number of parameters is $71\%$ of that of SwinJSCC w/ SA.
\end{abstract}


\section{Introduction}
\IEEEPARstart{J}{oint} source-channel coding (JSCC) merges source coding and channel coding into a single neural network and optimizes the reconstruction quality directly by end-to-end training. Image transmission schemes based on separate design follow the order of ``compress first, then protect'': the receiver must recover the bits without error before decoding, so that below the threshold of the channel code the bit errors make decoding fail and the reconstruction quality collapses; raising the threshold requires lowering the rate, and at high signal-to-noise ratio (SNR) the quality is then limited by the compression stage. JSCC avoids the bit layer entirely: the encoder outputs channel symbols directly and maintains a usable reconstruction quality over the SNR range covered by training, which makes it a key technique of semantic communications \cite{ref1,ref2}.

Research on JSCC aims at improving the end-to-end reconstruction quality. Frameworks for text \cite{ref3}, video \cite{ref4} and point clouds \cite{ref5} design their encoders and decoders for the redundancy form and the distortion measure of the respective content, and images are the most thoroughly studied modality. Improvements in image JSCC concentrate on the modeling of inter-position dependencies in the encoder and on the reconstruction from features to image in the decoder. DeepJSCC \cite{ref6} was the first to build the encoder and decoder from convolutional networks and outperformed the combination of separate compression and capacity-approaching channel codes at the same channel bandwidth ratio, which showed that end-to-end training can outperform separate design. The receptive field of a convolutional network grows with depth, so long-range dependencies have to be established indirectly by stacking layers. Later codecs replaced the convolutional networks by vision transformers (ViTs) \cite{ref7}, where self-attention connects every position with all positions directly and the receptive field is no longer restricted; the computation and memory, however, grow quadratically with the sequence length, which is prohibitive at high resolution. The Swin transformer \cite{ref8} restricts attention to shifted windows so that the computation grows linearly with the image area, and SwinJSCC \cite{ref9} builds its codec from Swin transformers, reaching a better reconstruction quality than convolutional schemes at the same bandwidth; the window partition forces the exchange of information across windows to pass through several layers, and the complexity inside a window still grows quadratically with the window area. Recent work replaces the codec by a visual state space model (VSSM) \cite{ref10}, which serializes the two-dimensional feature map along rows and columns and performs a selective scan, so that the complexity is linear in the sequence length and the parameter size, the number of multiply-accumulate operations and the inference delay are all lower than those of SwinJSCC at the same number of blocks. As for the state, the sequence operator of a VSSM originates from structured state space models \cite{ref15,ref16}: the hidden state is a vector that is independent across channels, the transition is a scalar for each channel, the transition and input matrices are generated from the current input by linear projections, and the update rule is determined by the input alone, independently of the content already accumulated in the hidden state. On the decoder side, generative models can improve the perceptual quality at low SNR and high compression ratio: a semantics-guided diffusion process replaces pixel-wise reconstruction \cite{ref11}, a variational autoencoder and a generative adversarial network jointly optimize pixel and perceptual metrics \cite{ref12}, a U-Net generator with adversarial training replaces the decoder \cite{ref13}, and the diffusion sampling is reduced to a single step to cut the number of iterations \cite{ref14}. The reconstructed images of these schemes are closer to the distribution of natural images, but the generation has to be completed at the decoder by multi-step iteration or adversarial training, which costs more computation and memory than the other methods and therefore limits the inference delay and the on-device deployment; the pretrained prior and the additional training stage also raise the training cost.

All these methods assume fixed parameters: the parameters are no longer updated after training, and inference only changes the computation applied to the current input. Historical information can therefore reside only in a context window of limited length or be frozen into fixed parameters; information outside the window cannot be retrieved at inference, and updating the model on new data requires retraining, which overwrites the knowledge already stored in the parameters.

Nested learning (NL) \cite{ref17} was proposed to address this problem and has since become an active direction in sequence modeling. It represents the model as a set of nested optimization problems, each with its own context flow and update rate: some parts are updated at every position, others stay unchanged for a long time. The gradient optimizer itself is also interpreted as an associative memory that compresses gradient information. The model can thus modify its own update algorithm during inference, and memory changes from a short/long-term dichotomy into a set of modules arranged by frequency. The authors instantiated it as HOPE and reported promising results on language modeling, knowledge injection, few-shot generalization, continual learning and long-context reasoning. NL has been applied to a variety of tasks. NL-MambaXCT \cite{ref18} connects two-timescale parameter dynamics to a Mamba network and reaches a higher accuracy than convolutional, attention-based and single-timescale Mamba baselines on industrial CT defect classification with scarce annotations; NestedKV \cite{ref19} follows the multi-timescale structure of continuous memory systems to compress the key-value cache of long contexts; NeST-S6 \cite{ref20} connects nested memory to a selective state space model for spatio-temporal grid forecasting of mobile traffic and reduces the prediction error under distribution shift. In computer vision, VisionHOPE \cite{ref21} is the first general-purpose visual backbone built from a self-modifying learning system, with self-referential nested learning (SRNL) as its sequence operator. In this operator the content of the memory and the way it is updated change together during the forward pass of a single image: the key and value written into the memory, the magnitude of a single update and the proportion of the old content that is retained are all given by the accumulated memory rather than by fixed input projections. It reaches the best level among models of the same size on classification, detection and semantic segmentation. None of these evaluations, however, involves channel transmission; the memory evolves only within a single image and the redundancy across frames is not exploited. When the structure is used for image JSCC, no quantity inside the operator carries the channel condition, so the way of connecting it has to be designed separately.

The goal of channel adaptation is to let a single JSCC model cover channel conditions that differ between training and test. Existing methods fall into two classes. One class introduces modules or modulation coefficients outside the codec: ADJSCC \cite{ref22} weights the features by SNR with an attention feature module; Hyper-AJSCC \cite{ref23} generates part of the parameters by a hypernetwork conditioned on SNR and reaches a comparable performance with fewer parameters and less computation; a gating network \cite{ref24} selects semantic features by SNR; two examples target vision transformers, namely the Channel ModNet attached to Swin blocks as a plug-in \cite{ref9} and the CSI Embedding that embeds multi-user SNR into every encoding block \cite{ref25}, the latter reaching a comparable performance with far fewer parameters than Channel ModNet. The price of this class is additional parameters and multiply-accumulate operations, and the added parameters can approach the main body of a complete JSCC model. Work since 2025 refines the modulation to the stage and block level: DecompJSCC \cite{ref26} introduces SNR-conditioned block attention residuals in every encoder stage and an affine correction at the receiver, and moves the rate control after encoding, with an adaptation part far smaller than the Adaptive ModNet of SwinJSCC; SADJSCC \cite{ref27} builds a semantic-aware module by Gaussian discriminant analysis and preserves the semantic attributes at low SNR. What the two share is a finer granularity of the conditioning signal, but the signal is still connected as an extra module, extra token or extra correction layer. The other class writes the SNR into the state of the backbone itself. The CSI-ReST of MambaJSCC \cite{ref10} replaces one component of the state by the SNR itself and re-injects it into the residual state to mitigate the decay of the injection as the sequence advances. This class adds no module, and the parameter and computation cost depends on the way of writing. On video and digital links, channel information has also been used to adjust the granularity at which Mamba extracts semantics frame by frame \cite{ref28}, where the guidance and the recovery are still implemented by extra modules. State-level injection adds no module, but there is no established basis for the write position, the write form or the refresh interval. Plug-in methods only change the form in which the conditioning signal is connected; state-level methods adopt replacement as the only form of injection and set the refresh interval empirically. Neither class specifies the three choices at the same time.

To address these issues, this paper proposes SRNLJSCC, an image joint source-channel coding method that takes a self-referential nested learning operator as its visual backbone. The SRNL operator organizes the computation in chunks: every update quantity inside a chunk is generated from the memory at the chunk boundary, the generation and the output at each position inside a chunk are parallel over positions, and serial advancement occurs only between chunks \cite{ref21}. This paper builds the codec from this operator and determines the form in which the channel condition is connected. The decay rate across chunks is analyzed first, and the write interval is then determined from it so that every chunk receives an injection of the same magnitude. The analysis shows that the effect of a write covers the whole chunk. On this basis, additive memory injection (CSI-AMI) is designed, whose superposed amount is determined by training; the injection is performed once at the entry of every chunk to compensate for the decay across chunks, and no system module is added. The SRNL operator and CSI-AMI form the SRNL-CA block. With this block as the backbone, SRNLJSCC adopts a multi-stage structure whose resolution decreases stage by stage, so that inputs of different scales are encoded and decoded effectively.

The main contributions of this paper are as follows.

\begin{enumerate}
\item \textbf{Architecture design:} SRNLJSCC is proposed, an image joint source-channel coding method that takes a self-referential nested learning operator as its visual backbone. The codec is built from SRNL-CA blocks as basic units in a multi-stage structure whose resolution decreases stage by stage to accommodate inputs of different scales; channel adaptation requires no separate module, because the channel state information is written into the memory of the operator itself at the entry of every chunk, so that the backbone and the channel adaptation share one and the same block structure.

\item \textbf{Theoretical analysis:} The influence of the advancement across chunks on the channel state information injection is analyzed. Since all quantities generated inside a chunk and the readout take the memory at the chunk boundary, the injection does not decay within a chunk; across chunks the injection is not amplified, and the upper bound on its remaining fraction decreases with the chunk length and tends to a positive limit. The refresh interval is determined from this result so that every chunk receives an injection of the same order of magnitude.

\item \textbf{Channel injection method:} Additive memory injection (CSI-AMI) is proposed, which superposes the product of a learnable coefficient and the normalized SNR onto the same position of the matrix memories without replacing the original value. The coefficients are initialized to zero and their values are determined by training, so that the injected amount varies linearly with the SNR; the injection is performed once at the entry of every chunk to compensate for the decay across chunks. The method does not change the dimensionality of the state or of the features and adds no network layer: each block and each scanning direction adds only three scalars, corresponding to the content, key and value matrix memories.

\item \textbf{Experimental evaluation:} Experiments are carried out on CelebA \cite{ref29} over several SNR levels of the additive white Gaussian noise channel. The results show that PSNR and MSSSIM are improved relative to MambaJSCC; after training the three sets of injection coefficients all deviate clearly from their zero initialization, which indicates that the CSI injection enters the operator through the content and value memories.
\end{enumerate}

The remainder of this paper is organized as follows. Section~II introduces the self-referential nested learning operator and the system model. Section~III describes the proposed way of writing the channel state information and the structure of the SRNL-CA block. Section~IV then reports the experimental results and Section~V concludes the paper.

This paper denotes sets by hollow letters, loss functions, mappings and operators by calligraphic letters, and follows \cite{ref21} in denoting the memory quintuple and the direction and position sets by $\mathcal{M}$, $\mathcal{D}$ and $\mathcal{I}_b$; feature maps, vectors, matrices and tensors are denoted by bold italic letters; scalars by plain italic letters; and function names, network components and units by upright letters.

\section{System Model of SRNLJSCC}

\subsection{Background on VisionHOPE}

The state space model (SSM) with a recurrent structure is a powerful design for visual backbones \cite{ref32}. Mamba lets the input at each position determine a transition, so that information is propagated or forgotten selectively, but the rule that generates the transition is still fixed \cite{ref33}; test-time training (TTT) lets the rule that produces the state vary with the input through an inner learner, but the inner learner is still specified by the trained backbone \cite{ref34}. Building on NL \cite{ref17}, the VisionHOPE operator \cite{ref21} couples five types of memory within an image: content, key, value, update step size and retention factor; as the sequence advances and the visual context accumulates, the content memory evolves together with the memories that govern its update.

The VisionHOPE operator applies self-referential nested learning to a two-dimensional feature map by scanning along four directions $\mathcal{D}=\{\rightarrow,\leftarrow,\downarrow,\uparrow\}$, where $H$ and $W$ are the height and width of the feature map. Along the row directions the $H\times W$ positions are arranged row by row from left to right, along the column directions column by column from top to bottom, and the remaining two directions are the reversals, with the sequence length denoted by $T=HW$. The SRNL instance of each direction divides the $D_m$ channels of the feature map into $n_h=D_m/d$ attention heads, each maintaining its own memory quintuple, where $D_m$ is the internal width of the operator and $d$ the dimension of a single head. The $D_m$-dimensional feature at position $t$ is denoted by $\boldsymbol{z}_t\in\mathbb{R}^{D_m}$, and its $d$-dimensional slice at head $i$ by $\boldsymbol{x}^{(i)}_t\in\mathbb{R}^{d}$; below, the superscripts are omitted when neither direction nor head is distinguished, and $\boldsymbol{x}_t$ refers to one given direction and one head. The self-referential state of a single instance is the memory quintuple $\mathcal{M}=(\boldsymbol{M}^{m},\boldsymbol{M}^{k},\boldsymbol{M}^{v},\boldsymbol{m}^{\eta},\boldsymbol{m}^{\alpha})$: $\boldsymbol{M}^{m}$ is a $d\times d$ matrix that stores the content; $\boldsymbol{M}^{k}$ and $\boldsymbol{M}^{v}$ are also $d\times d$ matrices that generate the key and value representations; $\boldsymbol{m}^{\eta}$ and $\boldsymbol{m}^{\alpha}$ are $1\times d$ row vectors that control the update step size and the retention factor.

The memory is updated by self-referential delta gradient descent (SR-DGD). The state at position $t$ is obtained by updating the state at position $t-1$. The key and value at position $t$ are $\boldsymbol{k}_t,\boldsymbol{v}_t\in\mathbb{R}^{d}$, the candidate step size and the retention factor are $\eta_t>0$ and $\alpha_t\in(0,1)$, and all four are generated by \eqref{eq:4}; the executed step size after clipping is denoted by $\tilde\eta_t$ and given by \eqref{eq:2} and \eqref{eq:3}; $\boldsymbol{I}_d$ is the $d\times d$ identity matrix, $\|\cdot\|_2$ is the Euclidean norm for vectors and the spectral norm for matrices, and $\epsilon$ is a small positive constant that ensures numerical stability. The subscript of the quintuple is written as $\Box\in\{m,k,v,\eta,\alpha\}$, and the five memories share one and the same recursion. The key--value difference is denoted by $\boldsymbol{\delta}_t\triangleq\boldsymbol{k}_t-\boldsymbol{v}_t$; self-referentiality means that every memory generates its own update target from its own state: $\hat{\boldsymbol{v}}^{\Box}_t\triangleq \boldsymbol{M}_{t-1}^{\Box}\boldsymbol{v}_t$. The learning signal is therefore the difference between the response of the memory on the current key and the self-referential target, $\boldsymbol{M}^{\Box}_{t-1}\boldsymbol{k}_t-\hat{\boldsymbol{v}}^{\Box}_t=\boldsymbol{M}^{\Box}_{t-1}\boldsymbol{\delta}_t$, and the position-wise recursion reads
\begin{equation}
\label{eq:1}
\boldsymbol{M}^{\Box}_t=\boldsymbol{M}^{\Box}_{t-1}\big(\alpha_t \boldsymbol{I}_d-\tilde\eta_t \boldsymbol{k}_t \boldsymbol{k}_t^{\mathrm{T}}\big)-\tilde\eta_t\,\big(\boldsymbol{M}^{\Box}_{t-1}\boldsymbol{\delta}_t\big)\boldsymbol{k}_t^{\mathrm{T}},
\end{equation}
\begin{equation}
\label{eq:2}
\begin{aligned}
\rho_t&=\sqrt{\|\boldsymbol{\delta}_t\|_2^2+\epsilon^2}+\epsilon,\qquad
\eta^{\mathrm{inj}}_t=\frac{1-\alpha_t}{\rho_t},\\
\bar\eta_t&=\eta^{\mathrm{inj}}_t\Big(1-\exp\big(-\eta_t/\eta^{\mathrm{inj}}_t\big)\Big),
\end{aligned}
\end{equation}
\begin{equation}
\label{eq:3}
\eta^{\mathrm{spec}}_t=\frac{2\alpha_t}{\|\boldsymbol{k}_t\|_2^2},\qquad
\tilde\eta_t=\min\big(\bar\eta_t,\ \eta^{\mathrm{spec}}_t\big).
\end{equation}

Since the transition matrix of \eqref{eq:1} contains a rank-one key outer product, its spectral norm can exceed one when the candidate step size is not clipped, and the memory norm would then grow along the sequence; because the update itself is generated from the memory being updated, the growth is also fed back and accumulates. The step size is therefore clipped after generation, first by the soft cap of \eqref{eq:2} and then by the spectral clamp of \eqref{eq:3}. $\bar\eta_t$ saturates as it approaches $\eta^{\mathrm{inj}}_t$, and $\eta^{\mathrm{spec}}_t$ takes effect only when the candidate step size leaves the allowed range.

The state update of \eqref{eq:1} and the memory mapping across positions have to be executed serially. To speed up inference, the sequence along direction $r$ is cut into chunks of equal length, the chunk length is denoted by $C_r$, and the chunk boundaries are aligned with whole rows or columns of the feature map. The key, value, step size and retention factor are the update quantities, and the update quantities required at every position of a chunk are generated from the state at the chunk entry, which is denoted by $\boldsymbol{M}_b$, where $b=C_r\lfloor (t-1)/C_r\rfloor$ is the index of the chunk boundary and the positions inside the chunk are $b+1,\dots,b+C_r$. Then
\begin{equation}
\label{eq:4}
\begin{aligned}
&\boldsymbol{k}_t=\frac{\boldsymbol{M}^{k}_{b}\boldsymbol{x}_t}{\sqrt{\|\boldsymbol{M}^{k}_{b}\boldsymbol{x}_t\|_2^2+\epsilon}},\qquad
\boldsymbol{v}_t=\boldsymbol{M}^{v}_{b}\boldsymbol{x}_t,\\
&\eta_t=\phi^{\eta}\!\left(\langle \boldsymbol{m}^{\eta}_{b},\boldsymbol{x}_t\rangle\right),\qquad
\alpha_t=\phi^{\alpha}\!\left(\langle \boldsymbol{m}^{\alpha}_{b},\boldsymbol{x}_t\rangle\right).
\end{aligned}
\end{equation}

$\boldsymbol{M}^{k}$ and $\boldsymbol{M}^{v}$ act on $\boldsymbol{x}_t$ to give the key and the value, while $\boldsymbol{m}^{\eta}$ and $\boldsymbol{m}^{\alpha}$ are inner-producted with $\boldsymbol{x}_t$ and then mapped by two monotone mappings to the candidate step size $\eta_t$ and the retention factor $\alpha_t$; these two are used only to rewrite the state and do not enter the output. The first equation of \eqref{eq:4} makes $\|\boldsymbol{k}_t\|_2\le1$ hold strictly. The functions $\phi^{\eta}$ and $\phi^{\alpha}$ map the scalar memory outputs to the candidate step size $\eta_t$ and the retention factor $\alpha_t$, respectively.

In addition, the multiplier matrix of \eqref{eq:1} can be decomposed into the transition matrix $\boldsymbol{A}_t$ of the retained memory and the self-referential update matrix $\boldsymbol{B}_t$:
\begin{equation}
\label{eq:5}
\begin{aligned}
&\boldsymbol{A}_t=\alpha_t\boldsymbol{I}_d-\tilde\eta_t \boldsymbol{k}_t\boldsymbol{k}_t^{\mathrm{T}},\qquad
\boldsymbol{B}_t=-\tilde\eta_t\,\boldsymbol{\delta}_t \boldsymbol{k}_t^{\mathrm{T}},\\
&\boldsymbol{T}_t=\boldsymbol{A}_t+\boldsymbol{B}_t.
\end{aligned}
\end{equation}

Here $\boldsymbol{T}_t$ is the complete controlled transition that governs the memory update at a single position. Under the key normalization $\|\boldsymbol{k}_t\|_2\le1$, $\|\boldsymbol{A}_t\|_2\le\alpha_t$ and $\|\boldsymbol{B}_t\|_2<1-\alpha_t$, and the two bounds sum to one, so the overall transition is non-expansive. The recursion within a chunk can be written as
\begin{equation}
\label{eq:6}
\boldsymbol{M}_t^\Box=\boldsymbol{M}_{t-1}^\Box\boldsymbol{A}_t+\boldsymbol{M}_b^\Box\boldsymbol{B}_t,\qquad t=b+1,\dots,b+C_r,
\end{equation}
that is, $\boldsymbol{A}_t$ accumulates on the memory inside the chunk while $\boldsymbol{B}_t$ acts on the fixed memory at the chunk boundary. By induction the memory inside a chunk is a right-multiplicative accumulation of the chunk-boundary memory:
\begin{equation}
\label{eq:7}
\boldsymbol{M}^{\Box}_t=\boldsymbol{M}^{\Box}_b\,\boldsymbol{G}_t,\qquad
\boldsymbol{G}_b=\boldsymbol{I}_d,\qquad
\boldsymbol{G}_t=\boldsymbol{G}_{t-1}\boldsymbol{A}_t+\boldsymbol{B}_t.
\end{equation}

Since $\boldsymbol{A}_t$ and $\boldsymbol{B}_t$ do not depend on the specific memory, the five memories share one and the same accumulated matrix. At the end of the chunk the five memories are all multiplied by $\boldsymbol{G}_{b+C_r}$ to advance to the next chunk, $\boldsymbol{M}^{\Box}_{b+C_r}=\boldsymbol{M}^{\Box}_{b}\boldsymbol{G}_{b+C_r}$; $\boldsymbol{G}_{b+C_r}$ depends on the chunk-boundary memory of the preceding chunk, so chunks can only be advanced sequentially.

Finally, the output is the product of the content memory at the chunk entry and the query of the head: $\boldsymbol{y}^{(i)}_t=\boldsymbol{M}^{m,(i)}_{b}\boldsymbol{q}^{(i)}_t$, where $\boldsymbol{q}^{(i)}_t$ is the $d$-dimensional slice at head $i$ of $\boldsymbol{W}_q\boldsymbol{z}_t\in\mathbb{R}^{D_m}$, and $\boldsymbol{W}_q\in\mathbb{R}^{D_m\times D_m}$ acts on the complete feature $\boldsymbol{z}_t$ first, with the four directions sharing one set of parameters. The output sequence of each direction is added channel-wise to the operator input, then de-serialized back to the feature-map grid and summed with the direction weights.

\subsection{Overview of SRNLJSCC}

\begin{figure*}[!t]
\centering
\includegraphics[width=\textwidth]{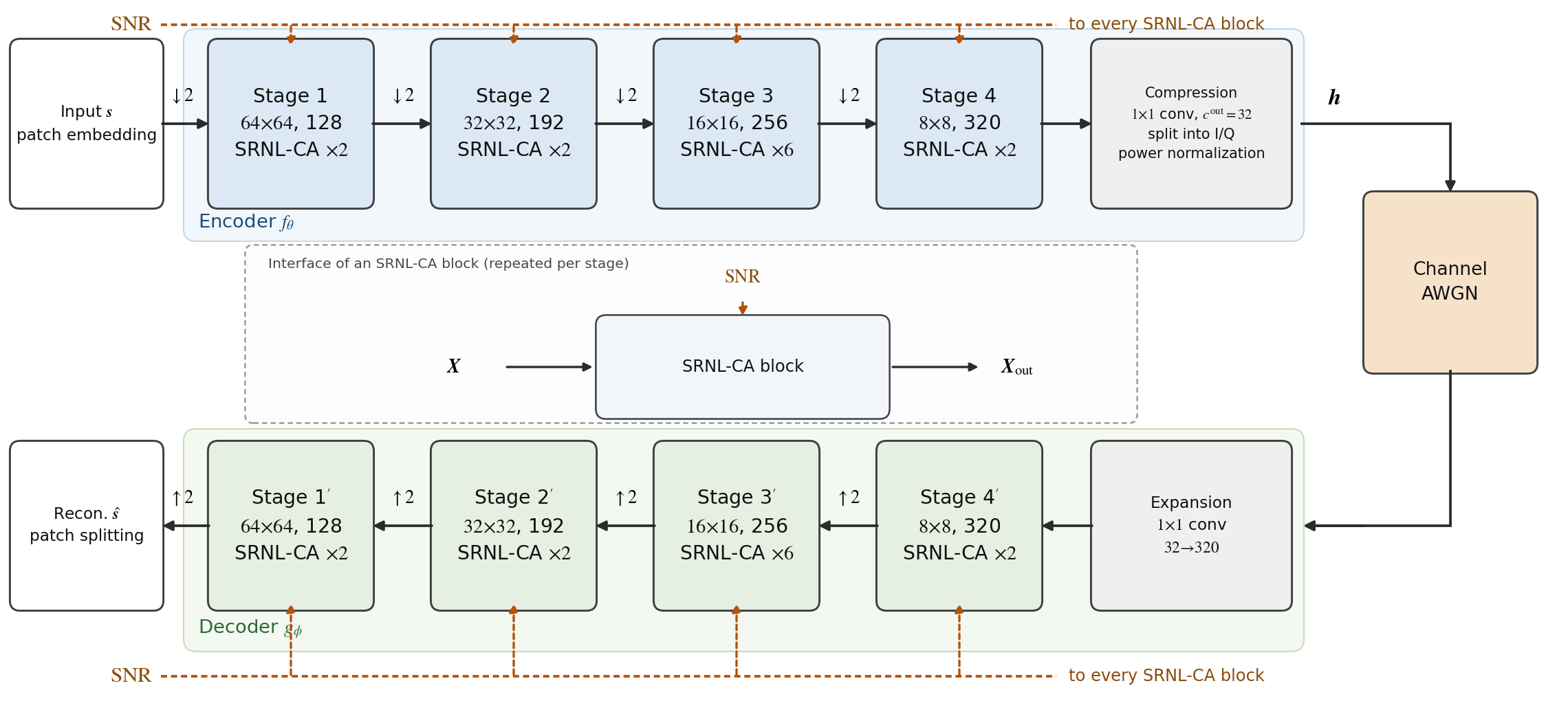}
\caption{Overall structure of the proposed SRNLJSCC, illustrated for a $128\times128$ input image. Each stage is labelled by the number of patches (height $\times$ width) and the feature dimension, and $\downarrow 2$ and $\uparrow 2$ beside the arrows indicate that the height and width of the patches are halved or doubled. The light blue and light green panels mark the extents of the encoder and the decoder, respectively; the compression module and the power normalization belong to the encoder, and the expansion module belongs to the decoder. The orange dashed lines show the SNR delivered to every SRNL-CA block.}
\label{fig:1}
\end{figure*}

SRNLJSCC consists of an encoder, a wireless channel and a decoder. The encoder and the decoder both have 4 stages, and each stage is formed by a number of SRNL-CA blocks arranged in sequence. Inside a single SRNL-CA block the SRNL operator scans along four directions in parallel, each maintaining its own set of memories. The channel state information is written into the operator state at the entry of every block. The overall structure is shown in Fig.~\ref{fig:1}, where the dashed box in the middle of the figure gives the interface of the block with the system: the input is the feature $\boldsymbol{X}$ and the SNR in dB, the output is $\boldsymbol{X}_{\mathrm{out}}$, and each stage is formed by a number of such blocks arranged in sequence.

At the transmitter, the source image $\boldsymbol{s}\in\mathbb{R}^{3\times P\times Q}$ is encoded by the encoder $f_\theta$ into the channel input $\boldsymbol{h}=f_\theta(\boldsymbol{s},\mathrm{SNR})$, where $P$ and $Q$ are the height and width of the image. Let $c,p,w$ denote the number of channels, the height and the width of the channel input signal; then $cpw$ is the number of channel uses. The channel bandwidth ratio (CBR) is defined as
\begin{equation}
\label{eq:8}
\mathrm{CBR}=\frac{c\times p\times w}{3\times P\times Q}.
\end{equation}

The encoder consists of 4 encoding stages and one convolutional compression module. In the first stage the input image $\boldsymbol{s}$ is first passed to a two-dimensional patch embedding module and divided into non-overlapping patches, giving $p_1\times w_1$ patches of $c^e_1$-dimensional features each; these patches are processed in sequence by $n^e_1$ SRNL-CA blocks, whose four-directional SRNL operators adjust the memory update according to the channel state information and encode the features while keeping the number of patches and the feature dimension unchanged. The patches are then passed to the second stage, where a two-dimensional patch merging module first merges every $2\times2$ neighboring patches into one, giving $p_2\times w_2$ patches of $c^e_2$-dimensional features, which are then processed by $n^e_2$ SRNL-CA blocks. The remaining two stages repeat this process, and the $k$-th stage has $p_k\times w_k$ patches, a feature dimension of $c^e_k$ and $n^e_k$ SRNL-CA blocks. The patches output by the last stage are passed to the convolutional compression module, compressed by a convolutional network to the prescribed number of channel uses, and power-normalized to give the channel input $\boldsymbol{h}$.

The channel input $\boldsymbol{h}$ is transmitted over the additive white Gaussian noise channel and passed to the decoder $g_\phi$. The stage order of the decoder is the reverse of that of the encoder: at the entry, the convolutional expansion module first expands the received signal into patches of the same shape as in the last encoder stage, that is, $p_4\times w_4$ patches of $c^e_4$-dimensional features, which are processed by the same number of SRNL-CA blocks as in the last encoder stage, each adjusting the memory update according to the channel state information so as to recover the features of the source image from the noisy patches; the two middle stages first double the height and width of the patches and reduce the feature dimension through two-dimensional patch splitting, and are then processed by the same number of SRNL-CA blocks as in the corresponding encoder stage; the last stage first applies its SRNL-CA blocks and then restores the number of patches to $P\times Q$ and compresses the feature dimension to 3 through two-dimensional patch splitting, giving the reconstructed image $\hat{\boldsymbol{s}}$. The SNR is delivered to every SRNL-CA block of both the encoder and the decoder, and the block interface takes the form $(\boldsymbol{X},\mathrm{SNR})\to(\boldsymbol{X}_{\mathrm{out}})$.

The encoder and the decoder are trained jointly to minimize the distortion between the source image and the reconstructed image,
\begin{equation}
\label{eq:9}
\mathcal{L}=\mathrm{d}(\boldsymbol{s},\hat{\boldsymbol{s}}),
\end{equation}
where $\mathrm{d}(\cdot)$ is a distortion or perceptual loss determined by the evaluation metric.

\section{Design of the SRNL-CA Module}

This section proposes the way of superposing channel state information (CSI) into the chunk-boundary memory (CSI-AMI), from which the SRNL-CA operator and the block structure follow.

\subsection{Carrying CSI in the Chunk-Boundary Memory}

The memory is the state inside the operator, and the chunk-boundary memory $\boldsymbol{M}^{\Box}_b$ is its value at the chunk input. By the generation equations \eqref{eq:4} of Section~II-A, all update quantities, transition matrices and outputs inside a chunk are generated from this state, so the injection position determines the part of the operator on which the channel state information can act; this paper writes the channel state information into the chunk-boundary memory. The injection only changes the value of this state and does not change the order of the computations of the operator, from which the two properties below follow.

\begin{enumerate}
\item The CSI injection does not decay within a chunk, and the injected amount does not vary with the position inside the chunk. By \eqref{eq:4}, the key, the value, the step size and retention factor, and the readout at every position of the chunk are all generated from $\boldsymbol{M}^{\Box}_b$, and the injection is performed only once there.

\item The injection is not amplified as chunks advance, and the upper bound on its remaining fraction decreases with the chunk length and tends to a positive limit. The advancement across chunks is carried by the accumulated matrix $\boldsymbol{G}_{b+C_r}$ of \eqref{eq:7}; $\|\boldsymbol{G}_{b+C_r}\|_2<1$ holds for any chunk length by the stability result of \cite{ref21}, so the injection is not amplified by one advancement. The remaining fraction of a single write after one advancement, and how its upper bound varies with the chunk length, are given in Appendix~A; the process of writing and of the residual is illustrated in Fig.~\ref{fig:3}(b).
\end{enumerate}

The channel state information is written into the chunk-boundary memory by superposition: the original value is retained and a quantity equal to the product of the SNR and a learnable coefficient is added to it. The write point is the chunk entry, and the refresh interval $R$, the number of chunks between two consecutive writes, is taken as 1, that is, one write at the entry of every chunk. The reason for $R=1$ is that the channel condition should have an effect of the same order of magnitude on every chunk: by the second property, the effect of a single write decays chunk by chunk, so that when every other chunk is skipped, the chunks that receive no write inherit only the residual of the preceding chunk.

The three matrix memories $\boldsymbol{M}^{m}_0,\boldsymbol{M}^{k}_0,\boldsymbol{M}^{v}_0$ are free learnable parameters, and the injection position is chosen according to the structure; this paper takes $(0,0)$, so the injection changes only one scalar coordinate of the chunk-boundary memory. Which information in the features coordinate 0 corresponds to is not prescribed by the operator: $\boldsymbol{x}_t$ is the $d$-dimensional token obtained by splitting the chunk-entry feature, after it has been transformed by the gated convolution, by direction and by head, and $\boldsymbol{q}_t$ is obtained by applying $\boldsymbol{W}_q$ to the corresponding complete feature $\boldsymbol{z}_t$ and splitting it by head; both are learnable, so whether the injection is used is judged from the values of the coefficients after training. With a refresh at every chunk, all three memories are written at this coordinate:
\begin{equation}
\label{eq:10}
\boldsymbol{M}^{\Box}_{b}[r,i,0,0]\leftarrow \boldsymbol{M}^{\Box}_{b}[r,i,0,0]+\beta^{\Box}_{r}\gamma,\qquad \Box\in\{m,k,v\},
\end{equation}
where $\gamma$ is the normalized SNR, $r$ and $i$ are the scanning direction and the head index, and $\beta^{\Box}_{r}$ is the injection coefficient of the corresponding memory, shared across heads, one group per direction, trained together with the other parameters and fixed after training. The normalization makes the injected amount vary linearly with the input SNR, and its magnitude is bounded by the coefficient itself.

Let $\boldsymbol{E}=\boldsymbol{e}_0\boldsymbol{e}_0^{\mathrm{T}}$, where $\boldsymbol{e}_0$ is the first standard basis vector of $\mathbb{R}^{d}$, and let the superscript $+$ denote the quantity after injection; from $\boldsymbol{E}\boldsymbol{x}_t=x_{t,0}\boldsymbol{e}_0$ and $\boldsymbol{e}_0^{\mathrm{T}}\boldsymbol{q}_t=q_{t,0}$, the injection takes the following form inside the operator:
\begin{equation}
\label{eq:11}
\begin{aligned}
\boldsymbol{M}^{\Box,+}_{b}\boldsymbol{x}_t-\boldsymbol{M}^{\Box}_{b}\boldsymbol{x}_t&=\gamma\beta^{\Box}_r\,x_{t,0}\,\boldsymbol{e}_0,\qquad \Box\in\{k,v\},\\
\boldsymbol{M}^{m,+}_{b}\boldsymbol{q}_t-\boldsymbol{M}^{m}_{b}\boldsymbol{q}_t&=\gamma\beta^{m}_r\,q_{t,0}\,\boldsymbol{e}_0 .
\end{aligned}
\end{equation}

The injection adds one term to the 0-th component of $\boldsymbol{k}_t$, $\boldsymbol{v}_t$ and $\boldsymbol{y}_t$, and since the key--value difference $\boldsymbol{\delta}_t$ is obtained by subtracting the value from the key, its 0-th component changes accordingly. The form of this term determines whether the channel condition can be adjusted by training. MambaJSCC \cite{ref10} writes this element as the SNR itself, without a learnable coefficient. This paper instead superposes $\beta^{\Box}_r\gamma$ onto the original value, so that the injected amount is the product of the normalized SNR and a learnable coefficient, the latter initialized to zero.

At initialization the network contains no channel state information, and the injected values are determined by training. The generation of the step size and of the retention factor depends only on the two row-vector memories and on $\boldsymbol{x}_t$, and is by definition independent of the other matrix memories; by \eqref{eq:13}, however, the five memories are all multiplied at the end of a chunk by the within-chunk gain $\boldsymbol{G}_{b+C_r}$, which is composed of $\boldsymbol{k}_t,\boldsymbol{\delta}_t,\alpha_t,\tilde\eta_t$, and the injection changes $\boldsymbol{M}^k_b$ and $\boldsymbol{M}^v_b$, hence $\boldsymbol{k}_t$, $\boldsymbol{v}_t$ and $\boldsymbol{\delta}_t$, and hence the end-of-chunk values of the two row-vector memories together with the step size and the retention factor generated at the entry of the next chunk. Within the same chunk, $\rho_t$ depends on $\boldsymbol{\delta}_t$, and the injection cap of \eqref{eq:2} and the executed step size of \eqref{eq:3} also change with the injection. The channel condition has already entered these two quantities along the path above, so no injection is applied to the step-size and retention memories.

\subsection{Overall Design of the Module}

This subsection defines the operator inside a block: the injected entry state of a chunk is defined first, then the advancement of a single chunk and the operator form over the whole feature map, and finally the block structure in which the operator is embedded.

\noindent\textbf{Definition 1 (State injection operator):} Given a direction $r$ and a normalized SNR $\gamma$, the state injection operator is
\begin{equation}
\label{eq:12}
\begin{aligned}
\mathcal{J}^{(r)}_{\mathrm{SNR}}(\mathcal{M})=\Big(&\boldsymbol{M}^{m}+\beta^{m}_r\gamma\boldsymbol{E},\ \boldsymbol{M}^{k}+\beta^{k}_r\gamma\boldsymbol{E},\\
&\boldsymbol{M}^{v}+\beta^{v}_r\gamma\boldsymbol{E},\ \boldsymbol{m}^{\eta},\ \boldsymbol{m}^{\alpha}\Big),
\end{aligned}
\end{equation}
Given the chunk entry state $\mathcal{M}$ injected according to \eqref{eq:12} and the token $\boldsymbol{x}_t$ at position $t$ of the chunk, the key, the value, the candidate step size and the retention factor are generated by \eqref{eq:4}, where $\boldsymbol{M}^{k}$ and $\boldsymbol{M}^{v}$ take their injected values and $\boldsymbol{m}^{\eta},\boldsymbol{m}^{\alpha}$ are not injected.

\noindent\textbf{Definition 2 (Advancement of a single chunk):} According to the partition of Section~II-A, the sequence along direction $r$ is cut into chunks of length $C_r$, and the chunk boundary positions $b$ are $0,C_r,\dots,T-C_r$. $\mathcal{M}_b$ is the state at the chunk boundary $b$. The entry state is determined by the refresh criterion, and the end state is obtained by right-multiplying the entry state by the accumulated matrix:
\begin{equation}
\label{eq:13}
\begin{aligned}
\mathcal{M}^{+}_b&=\begin{cases}\mathcal{J}^{(r)}_{\mathrm{SNR}}(\mathcal{M}_b), & b\bmod (RC_r)=0,\\ \mathcal{M}_b, & \text{otherwise},\end{cases}\\
\mathcal{M}_{b+C_r}&=\mathcal{M}^{+}_b\,\boldsymbol{G}_{b+C_r},
\end{aligned}
\end{equation}
where $\boldsymbol{G}_{b+C_r}$ is accumulated according to \eqref{eq:7} and the modulus $RC_r$ in the criterion is the number of positions between two consecutive writes; the update quantities at every position of the chunk are generated from $\mathcal{M}^{+}_b$ and $\boldsymbol{x}_t$ according to \eqref{eq:4}. The initial value is
\begin{equation*}
\mathcal{M}_0=\big(\boldsymbol{M}^{m}_0,\boldsymbol{M}^{k}_0,\boldsymbol{M}^{v}_0,\boldsymbol{m}^{\eta}_0,\boldsymbol{m}^{\alpha}_0\big),
\end{equation*}
where the three matrix memories take random initial values and the two row-vector memories are set to zero.

The superposition of multiple writes can be explained by expanding \eqref{eq:12}. Let the value of any one of the three matrix memories at the chunk boundary $b$ be $\boldsymbol{M}_b$, let the accumulated matrix that advances the state at the chunk boundary $b'$ to the chunk boundary $b$ be $\boldsymbol{G}_{b':b}=\boldsymbol{G}_{b'+C_r}\boldsymbol{G}_{b'+2C_r}\cdots\boldsymbol{G}_{b}$ with $b'<b$ and the empty product taken as $\boldsymbol{I}_d$, let $\mathbf{1}[\cdot]$ be the indicator function, and let $\beta_r$ be the injection gain of that memory; then
\begin{equation}
\label{eq:14}
\boldsymbol{M}_b=\boldsymbol{M}_0\boldsymbol{G}_{0:b}+\sum_{b'<b}\mathbf{1}[b'\bmod (RC_r)=0]\,\gamma\beta_r\,\boldsymbol{E}\,\boldsymbol{G}_{b':b}.
\end{equation}

$\boldsymbol{E}$ has rank one and only one non-zero element at $(0,0)$, so right-multiplying any matrix by it leaves non-zero entries only in row 0, and $\boldsymbol{E}\boldsymbol{G}_{b':b}=\boldsymbol{e}_0\otimes(\boldsymbol{e}_0^{\mathrm{T}}\boldsymbol{G}_{b':b})$. The second term on the right-hand side of \eqref{eq:14} therefore occupies only row 0 for all three matrix memories; denoting its row 0 by the $d$-dimensional row vector $\boldsymbol{u}_b$, the chunk-boundary memory can always be written as
\begin{equation}
\label{eq:15}
\begin{aligned}
\boldsymbol{M}_b&=\boldsymbol{M}_0\boldsymbol{G}_{0:b}+\boldsymbol{e}_0\otimes\boldsymbol{u}_b,\qquad
\boldsymbol{u}_0=\boldsymbol{0},\\
\boldsymbol{u}_{b+C_r}&=\big(\boldsymbol{u}_b+\mathbf{1}[b\bmod (RC_r)=0]\,\gamma\beta_r\,\boldsymbol{e}_0^{\mathrm{T}}\big)\boldsymbol{G}_{b+C_r}.
\end{aligned}
\end{equation}

Here $\boldsymbol{u}_b$ is the part accumulated from the successive writes at the chunk boundary $b$, and $\boldsymbol{M}_0\boldsymbol{G}_{0:b}$ is the value obtained from the initial value by multiplying the actual accumulated matrix at every step without the write terms. The $\boldsymbol{G}_{b':b}$ here is the accumulated matrix along the actual trajectory, generated from the injected states.

\noindent\textbf{Definition 3 (SRNL-CA operator):} The parameter set of the operator is
\begin{equation*}
\begin{aligned}
\Theta_{\mathrm{op}}=\Big\{&\boldsymbol{W}_q,\ \{\boldsymbol{\lambda}_r,\beta^{m}_r,\beta^{k}_r,\beta^{v}_r\}_{r\in\mathcal{D}},\ \boldsymbol{\omega},\\
&\boldsymbol{M}^{m}_0,\boldsymbol{M}^{k}_0,\boldsymbol{M}^{v}_0,\ \boldsymbol{m}^{\eta}_0,\boldsymbol{m}^{\alpha}_0\Big\},
\end{aligned}
\end{equation*}
where $\boldsymbol{\lambda}_r\in\mathbb{R}^{D_m}$ is the per-channel fusion weight of direction $r$, initialized to 1, and $\boldsymbol{\omega}\in\mathbb{R}^{D_m}$ is the per-channel input weight, initialized to 1.

The per-chunk SRNL-CA operator is the nonlinear mapping
\begin{equation*}
\FCA:\mathbb{R}^{D_m\times H\times W}\to\mathbb{R}^{D_m\times H\times W},
\end{equation*}
whose value for input $\boldsymbol{Z}$, condition $\mathrm{SNR}$ and parameters $\Theta_{\mathrm{op}}$ is
\begin{equation}
\label{eq:16}
\begin{aligned}
\FCA(\boldsymbol{Z};\mathrm{SNR};\Theta_{\mathrm{op}})&=\sum_{r\in\mathcal{D}}\boldsymbol{\lambda}_r\odot\big(\mathcal{P}^{-1}_r(\boldsymbol{Y}_r)+\boldsymbol{\omega}\odot \boldsymbol{Z}\big),\\
\boldsymbol{Y}_r&=\Big[\boldsymbol{y}^{(r,i)}_{1:T}\Big]_{i=1}^{n_h},
\end{aligned}
\end{equation}
where $\boldsymbol{Z}\in\mathbb{R}^{D_m\times H\times W}$ is the input feature map of the operator; $\mathcal{P}_r$ arranges $\boldsymbol{Z}$ along direction $r$ into a sequence $\boldsymbol{Z}_r\in\mathbb{R}^{D_m\times T}$ of length $T$, whose $t$-th column is the $D_m$-dimensional feature $\boldsymbol{z}^{(r)}_t$ and whose $d$-dimensional slice at head $i$ is $\boldsymbol{x}^{(r,i)}_t$; $\mathcal{P}^{-1}_r$ is the inverse of $\mathcal{P}_r$; $\odot$ is the channel-wise product; and $\boldsymbol{Y}_r\in\mathbb{R}^{D_m\times T}$ is the output sequence before de-serialization, formed by the $T$ outputs $\boldsymbol{y}^{(r,i)}_t=\boldsymbol{M}^{m,(r,i)}_b\boldsymbol{q}^{(r,i)}_t$ of the $n_h$ heads, where $\boldsymbol{q}^{(r,i)}_t$ is the slice at head $i$ of $\boldsymbol{W}_q\boldsymbol{z}^{(r)}_t$ and $\mathcal{M}^{(r,i)}_{b}$ is recursed according to \eqref{eq:13}. By Definitions 2 and 3, the output at every position of a chunk depends only on $\mathcal{M}^{+}_b$ and $\boldsymbol{x}_t$, and positions do not influence each other through the memory.

\begin{figure*}[!t]
\centering
\includegraphics[width=\textwidth]{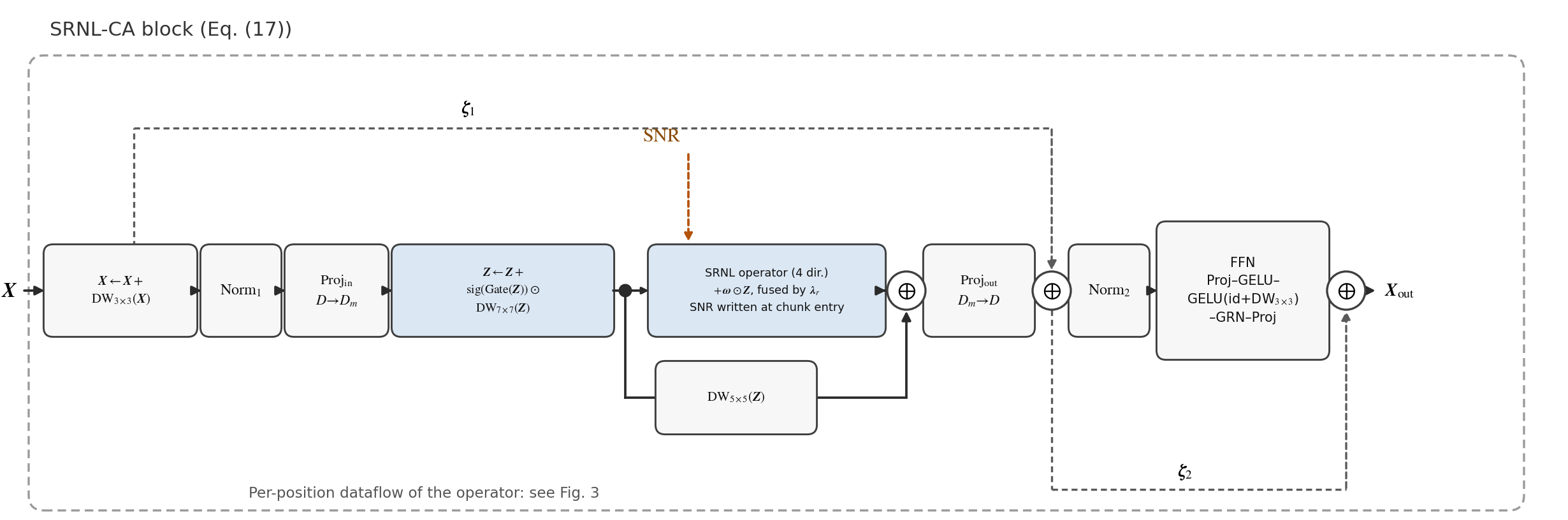}
\caption{Internal structure of an SRNL-CA block. The two blue boxes are, in order, the gated depth-wise convolution branch that generates the operator input and the four-directional SRNL operator; the orange dashed line indicates that the SNR enters the operator only and is written into the memory at the chunk boundary. The grey dashed lines are the two residual paths, with $\boldsymbol{\zeta}_1$ and $\boldsymbol{\zeta}_2$ the respective per-channel scaling coefficients initialized to $10^{-6}$. The $\mathrm{DW}_{5\times5}$ branch below the boxes is tapped from $\boldsymbol{Z}$, bypasses the operator and is added to its output; it and the $\mathrm{DW}_{7\times7}$ preceding the operator are two independent depth-wise convolutions.}
\label{fig:2}
\end{figure*}

The operator is used inside a block. The SRNL-CA block adopts a pre-normalized dual-residual structure, shown in Fig.~\ref{fig:2}. The SNR is passed in at the block entry and written by the operator into the three matrix memories at the chunk boundary, from where it acts on all positions of the chunk through the generation path of the operator itself; the local convolution and the feed-forward network contain no channel quantity. Let the block-entry feature be $\boldsymbol{X}$, whose number of channels is the block width $D$:
\begin{equation}
\label{eq:17}
\begin{aligned}
\boldsymbol{X}&\leftarrow \boldsymbol{X}+\mathrm{DW}_{3\times3}(\boldsymbol{X}),\\
\boldsymbol{X}_n&=\mathrm{Norm}_1(\boldsymbol{X}),\qquad \boldsymbol{Z}=\mathrm{Proj}_{\mathrm{in}}(\boldsymbol{X}_n),\\
\boldsymbol{Z}&\leftarrow \boldsymbol{Z}+\mathrm{sig}\big(\mathrm{Gate}(\boldsymbol{Z})\big)\odot\mathrm{DW}_{7\times7}(\boldsymbol{Z}),\\
\boldsymbol{Y}&=\FCA(\boldsymbol{Z};\mathrm{SNR}),\\
\boldsymbol{X}'&=\boldsymbol{X}+\boldsymbol{\zeta}_1\odot\mathrm{Proj}_{\mathrm{out}}\big(\boldsymbol{Y}+\mathrm{DW}_{5\times5}(\boldsymbol{Z})\big),\\
\boldsymbol{X}_{\mathrm{out}}&=\boldsymbol{X}'+\boldsymbol{\zeta}_2\odot\mathrm{FFN}\big(\mathrm{Norm}_2(\boldsymbol{X}')\big),
\end{aligned}
\end{equation}
where $\mathrm{DW}_{k\times k}$ denotes a depth-wise convolution with kernel size $k$, $\mathrm{Proj}_{\mathrm{in}}$ projects the normalized feature from the block width $D$ to $D_m$, $\boldsymbol{Z}$ is the operator input of Definition~3, $\mathrm{Gate}$ and $\mathrm{Proj}_{\mathrm{out}}$ are point-wise projections, the latter projecting the operator output from $D_m$ back to $D$; $\mathrm{sig}$ is the logistic function, $\boldsymbol{\zeta}_1,\boldsymbol{\zeta}_2$ are per-channel scaling coefficients initialized to $10^{-6}$, and the feed-forward network is $\mathrm{Proj}\to\mathrm{GELU}\to\mathrm{GELU}(\mathrm{id}+\mathrm{DW}_{3\times3})\to\mathrm{GRN}\to\mathrm{Proj}$ with a hidden width of $4D$. The second term of $\boldsymbol{Y}+\mathrm{DW}_{5\times5}(\boldsymbol{Z})$ in the fourth line of \eqref{eq:17} is the block-level local branch, which outside the operator is added to the fused $\boldsymbol{Y}$ only once. Together with the $\mathrm{DW}_{7\times7}$ applied to $\boldsymbol{Z}$ in the second line it forms two independent depth-wise convolutions: the former bypasses the operator, the latter precedes it.

\begin{algorithm}[!t]
\caption{Per-chunk forward pass of the single-direction SRNL-CA operator}
\label{alg:1}
\begin{algorithmic}
\REQUIRE serialized feature $\boldsymbol{Z}_r\in\mathbb{R}^{D_m\times T}$ of direction $r$, SNR, chunk length $C_r$, refresh interval $R$
\ENSURE sequence $\boldsymbol{Y}_r\in\mathbb{R}^{D_m\times T}$
\STATE $\mathcal{M}\leftarrow\mathcal{M}_0$
\FOR{chunk boundary $b=0,C_r,\dots,T-C_r$}
\STATE $\mathcal{M}^{+}\leftarrow\mathcal{M}$; \textbf{if} $b\bmod (RC_r)=0$ \textbf{then} apply \eqref{eq:12} to every head
\STATE $\boldsymbol{G}\leftarrow\boldsymbol{I}_d$
\FOR{position $t=b+1,\dots,b+C_r$ in the chunk (in parallel)}
\STATE generate $\boldsymbol{k},\boldsymbol{v},\boldsymbol{\delta},\eta,\alpha$ from $\mathcal{M}^{+}$ and $\boldsymbol{x}_{t}$ by \eqref{eq:4}
\STATE obtain $\tilde\eta$ from \eqref{eq:2} and \eqref{eq:3}, and $\boldsymbol{A},\boldsymbol{B}$ from \eqref{eq:5}
\STATE $\boldsymbol{G}\leftarrow\boldsymbol{G}\boldsymbol{A}+\boldsymbol{B}$
\STATE output $\boldsymbol{y}_{t}=\boldsymbol{M}^{m,+}\boldsymbol{q}_{t}$
\ENDFOR
\STATE $\mathcal{M}\leftarrow\mathcal{M}^{+}\boldsymbol{G}$ by \eqref{eq:13}
\ENDFOR
\STATE \textbf{return} $\boldsymbol{Y}_r$
\end{algorithmic}
\end{algorithm}

\begin{figure*}[!t]
\centering
\includegraphics[width=0.94\textwidth]{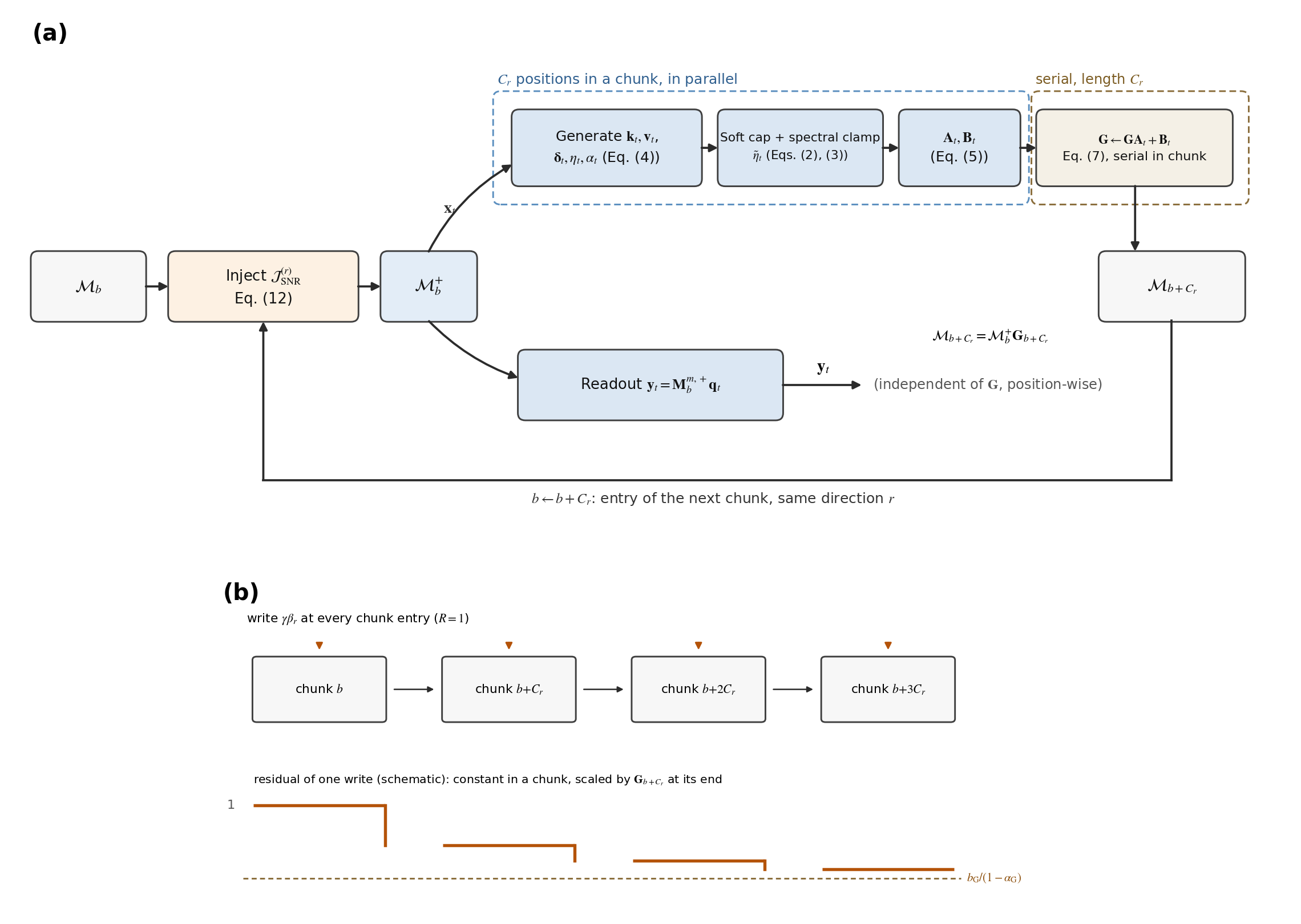}
\caption{Computational flow of the SRNL-CA operator and illustration of the injection. (a) Computational flow at position $t$ of a single chunk in a single direction, with the injection performed at the chunk entry; (b) writes and residuals of the channel state information across consecutive chunks: the write is performed only at the chunk entry, the amount of one write is unchanged inside the chunk, and it decays at the chunk end through the accumulated matrix $\boldsymbol{G}_{b+C_r}$; the dashed line marks the limit $b_{\mathrm{G}}/(1-\alpha_{\mathrm{G}})$ of the bound (A.1) of Appendix~A as the chunk length grows. The step heights are schematic and not drawn to scale.}
\label{fig:3}
\end{figure*}

The computational flow of the single-direction per-chunk forward pass is listed in Algorithm~\ref{alg:1} and its dataflow is shown in Fig.~\ref{fig:3}(a). Lines 5--10 of Algorithm~\ref{alg:1} are the only parallel segment inside a chunk. The accumulated-matrix recursion of line 8 has length $C_r$, but $\boldsymbol{A}_t,\boldsymbol{B}_t$ inside the chunk are generated once from the entry state and then fixed, so the recursion is an affine recursion with fixed coefficients; the form ``multiply by the accumulated matrix and add an offset'' is closed under composition of sub-segments, since the composition of two segments has the same form, and a prefix scan can therefore reduce the depth to $O(\log C_r)$. This paper implements it by sequential accumulation.

\section{Experimental Results}

\subsection{Experimental Setup}

SRNLJSCC is evaluated with the CelebA dataset \cite{ref29} for both training and test. The dataset contains 150000 face images for training and 15000 for test, all cropped to $128\times128$ in both training and test. The loss function is determined by the evaluation metric: PSNR measures the pixel-wise distortion, while MSSSIM \cite{ref30} and LPIPS \cite{ref31} measure the reconstruction quality from a human-perception perspective. One set of weights is trained for each of the three metrics, with the distortion term of \eqref{eq:9} taking the corresponding form: the squared error for PSNR, $1-\mathrm{MSSSIM}$ for MSSSIM, and LPIPS itself for LPIPS. PSNR is computed as the sum of the squared errors over the $3PQ$ elements without normalization by the number of elements. For ease of comparison, MSSSIM and LPIPS are converted to the dB form, $\mathrm{MSSSIM}\,(\mathrm{dB})=-10\lg(1-\mathrm{MSSSIM})$ and $\mathrm{LPIPS}\,(\mathrm{dB})=10\lg(\mathrm{LPIPS})$. The noise variance of the channel model is $\sigma_n^2=10^{-\mathrm{SNR}/10}$, with SNR in dB.

SRNLJSCC is compared with two representative JSCC schemes. 1) MambaJSCC \cite{ref10}: a generalized state space model is used as the sequence operator, and CSI-ReST is included, with the injection refreshed every $l_s=128$ tokens. 2) SwinJSCC w/ SA \cite{ref9}: SwinJSCC with Channel ModNet and without Rate ModNet. The number of parameters is the sum of the encoder and the decoder, computed for a $128\times128$ input and $\mathrm{CBR}=1/48$: MambaJSCC has $14.54$ M, SwinJSCC w/ SA has $28.24$ M and the proposed method has $20.17$ M, which is $5.63$ M ($39\%$) more than MambaJSCC and $8.07$ M less than SwinJSCC w/ SA, that is, $71\%$ of the latter. The block-level complexity is estimated for $D=128$: a single SRNL-CA block has about 242k parameters, with the operator working width $D_m=D$ and one $D\times D$ projection at each of the entry and the output; the VSSM-CA block of MambaJSCC has about 169k, so the former has about $43\%$ more, and the difference originates from the structure of the whole block rather than from the injection.

For the basic configuration of SRNLJSCC, the numbers of SRNL-CA blocks in the stages of the encoder and of the decoder are $[2,2,6,2]$ and the channel widths are $[128,192,256,320]$, with the patch embedding stride $S_p=2$. The number of output channels of the convolutional compression module is $c^{\mathrm{out}}=32$, which corresponds to $\mathrm{CBR}=1/48$. The head dimension inside the operator is $d=16$. The normalized SNR is $\gamma=(\mathrm{SNR}-1)/19$. The three matrix memories are initialized from a truncated normal distribution with standard deviation $0.01$ and the two row-vector memories are set to zero, which corresponds to an initial retention factor of $0.9$ and an initial step size of $0.025\ln 2$. The model is trained to convergence on a single NVIDIA RTX 4090 with the AdamW optimizer and an initial learning rate of $10^{-4}$. In training, each batch draws one SNR level at random from $\{1,3,5,7,9,11,13,15,17,20\}$ dB and uses it for the whole batch. The network has to cover different SNRs with unchanged parameters, so that the encoded representation is modulated by the SNR.

\subsection{Results and Analysis}

\begin{figure*}[!t]
\centering
\includegraphics[width=\textwidth]{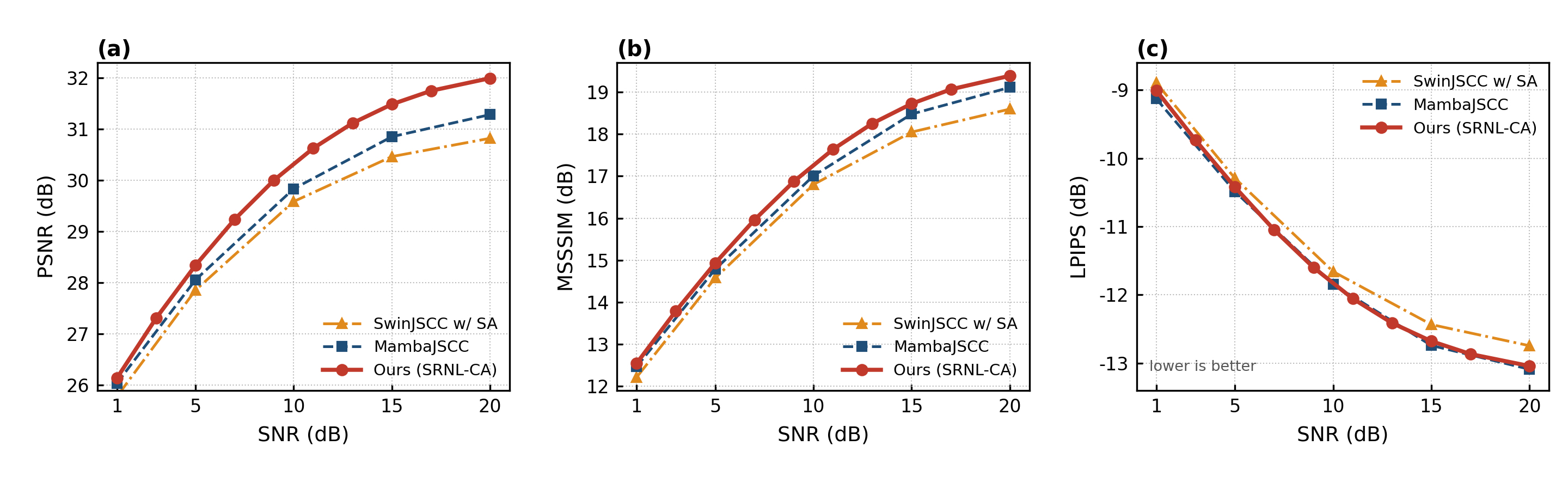}
\caption{The three metrics versus the SNR. CelebA, AWGN channel, $\mathrm{CBR}=1/48$. (a)~PSNR, (b)~MSSSIM, (c)~LPIPS.}
\label{fig:4}
\end{figure*}

Fig.~\ref{fig:4} shows the three metrics versus the SNR. Taking MambaJSCC as the reference, the PSNR gain of the proposed SRNLJSCC increases from $0.10$ dB at 1 dB to $0.71$ dB at 20 dB; the MSSSIM gain is $0.08$--$0.28$ dB; and the LPIPS curve essentially coincides with that of MambaJSCC in Fig.~\ref{fig:4}(c). Relative to SwinJSCC w/ SA, the three metrics are ahead by $0.10$--$1.17$ dB, $0.33$--$0.79$ dB and $0.11$--$0.30$ dB, respectively.

Whether the injected CSI is used during training is judged from the values of the coefficients after training. For the PSNR set the largest absolute values over all layers and directions are $|\beta^{m}|=1.25$, $|\beta^{k}|=0.039$ and $|\beta^{v}|=0.155$; for the LPIPS set they are $1.29$, $0.028$ and $0.174$. All three coefficients are initialized to zero, so if the injection were not used during training they would remain near zero; all three deviate clearly from it in practice. The two sets have the same distribution: the coefficient of the content memory is the largest, which is consistent with the output depending only on $\boldsymbol{M}^{m}$; the value memory comes next and enters the learning signal through the key--value difference; the key memory is the smallest, and since the key is normalized after generation, a change of its 0-th component is rescaled. This distribution indicates that the injection acts mainly through the content and value memories.

\section{Conclusion}

This paper proposed SRNLJSCC, an image joint source-channel coding method that takes a self-referential nested learning operator as its visual backbone. The codec forms a multi-stage structure of SRNL-CA blocks, and the channel condition is superposed into the chunk-boundary memory at the entry of every chunk by CSI-AMI, without any additional adaptation module. Experiments on CelebA show that, under the same channel bandwidth ratio, SRNLJSCC improves PSNR and MSSSIM relative to MambaJSCC and SwinJSCC w/ SA over 1--20 dB; the number of parameters is $20.17$ M, which is $71\%$ of that of SwinJSCC w/ SA; and after training the injection coefficients deviate clearly from their zero initialization, which indicates that the injection takes part in the computation at inference. Future work will apply SRNLJSCC to video transmission, extend the memory across frames so that the temporal redundancy is carried by the inherited memory, and examine the applicability of the structure to other resolutions and content types.

\appendices
\section{Residual of a Single Write as the Chunk Index Advances}
\label{app:A}
\renewcommand{\theequation}{\thesection.\arabic{equation}}
\setcounter{equation}{0}

This appendix discusses the upper bound on the remaining fraction of a single write after one advancement of the chunk, and its properties. From \eqref{eq:5}, under $\|\boldsymbol{k}_t\|_2\le1$ we have $\|\boldsymbol{A}_t\|_2\le\alpha_t$ and $\|\boldsymbol{B}_t\|_2<1-\alpha_t$; these two bounds hold for any injected value, since the key is normalized after generation so that $\|\boldsymbol{k}_t\|_2\le1$ does not depend on the value of the memory, and the clipping is applied after generation to the current key--value pair so that $\|\boldsymbol{B}_t\|_2<1-\alpha_t$ does not depend on the value of $\boldsymbol{\delta}_t$. Take the uniform bounds within a chunk
\begin{equation*}
\alpha_{\mathrm{G}}\triangleq\max_{t\in\mathcal{I}_b}\alpha_t,\qquad b_{\mathrm{G}}\triangleq\max_{t\in\mathcal{I}_b}\|\boldsymbol{B}_t\|_2,
\end{equation*}
where $\mathcal{I}_b=\{b+1,\dots,b+C_r\}$ is the set of positions of the chunk corresponding to the chunk boundary $b$ and $\triangleq$ denotes a definition. Since $\alpha_t\in(0,1)$, both maxima are attained within the chunk and $\alpha_{\mathrm{G}}<1$. Bounding \eqref{eq:6} term by term accordingly and substituting repeatedly with the initial value $\boldsymbol{G}_b=\boldsymbol{I}_d$, i.e.\ $\|\boldsymbol{G}_b\|_2=1$, gives
\begin{equation}
\label{eq:A1}
\|\boldsymbol{G}_{b+C_r}\|_2\le\alpha_{\mathrm{G}}^{C_r}+b_{\mathrm{G}}\,\frac{1-\alpha_{\mathrm{G}}^{C_r}}{1-\alpha_{\mathrm{G}}}.
\end{equation}

This is an upper bound on the remaining fraction. Denoting the right-hand side of \eqref{eq:A1} by $U(C_r)$, we have $U(0)=1$ and
\begin{equation*}
U(C_r)=\frac{b_{\mathrm{G}}}{1-\alpha_{\mathrm{G}}}+\alpha_{\mathrm{G}}^{C_r}\cdot\frac{1-\alpha_{\mathrm{G}}-b_{\mathrm{G}}}{1-\alpha_{\mathrm{G}}}.
\end{equation*}

The two terms have different origins: $\alpha_{\mathrm{G}}^{C_r}$ is the result of multiplying the initial value $\|\boldsymbol{G}_b\|_2=1$ by the retention factor $C_r$ times and decreases exponentially with the chunk length, whereas $b_{\mathrm{G}}(1-\alpha_{\mathrm{G}}^{C_r})/(1-\alpha_{\mathrm{G}})$ is the sum of the residuals of the individual steps $\boldsymbol{B}_t$ within the chunk and increases monotonically with the chunk length, saturating at $b_{\mathrm{G}}/(1-\alpha_{\mathrm{G}})$. The monotonicity of $U(C_r)$ is determined by the coefficient of $\alpha_{\mathrm{G}}^{C_r}$: for $b_{\mathrm{G}}<1-\alpha_{\mathrm{G}}$ the coefficient is positive, $U(C_r)$ decreases monotonically with the chunk length and tends to $b_{\mathrm{G}}/(1-\alpha_{\mathrm{G}})$; for $b_{\mathrm{G}}\ge1-\alpha_{\mathrm{G}}$ the coefficient is non-positive, $U(C_r)$ increases monotonically with the chunk length and is no smaller than $1$, in which case \eqref{eq:A1} provides no information about the decay and the non-amplification of the advancement across chunks is guaranteed by the stability result cited above.

When every other chunk is skipped, the residual inherited at the entry of a chunk that receives no write is at most $U(C_r)$ times the injected amount of the preceding chunk; with $R=1$ every chunk entry receives one write, so that all chunks obtain an injection of the same order of magnitude.


\begin{thebibliography}{34}

\bibitem{ref1}
L. X. Nguyen, A. D. Raha, P. S. Aung, D. Niyato, Z. Han, and C. S. Hong, ``A contemporary survey on semantic communications: Theory of mind, generative AI, and deep joint source-channel coding,'' \textit{IEEE Commun. Surveys Tuts.}, vol.~28, pp.~2377--2417, 2026.

\bibitem{ref2}
D. G\"{u}nd\"{u}z, Z. Qin, I. E. Aguerri, H. S. Dhillon, Z. Yang, A. Yener, K. K. Wong, and C.-B. Chae, ``Beyond transmitting bits: Context, semantics, and task-oriented communications,'' \textit{IEEE J. Sel. Areas Commun.}, vol.~41, no.~1, pp.~5--41, Jan. 2023.

\bibitem{ref3}
S. Yao, K. Niu, S. Wang, and J. Dai, ``Semantic coding for text transmission: An iterative design,'' \textit{IEEE Trans. Cogn. Commun. Netw.}, vol.~8, no.~4, pp.~1594--1603, Dec. 2022.

\bibitem{ref4}
S. Wang \textit{et al.}, ``Wireless deep video semantic transmission,'' \textit{IEEE J. Sel. Areas Commun.}, vol.~41, no.~1, pp.~214--229, Jan. 2023.

\bibitem{ref5}
C. Zhang, M. Liu, W. Huang, Y. Xu, Y. Xu, and D. He, ``Deep joint source-channel coding for wireless point cloud transmission,'' arXiv:2408.04889, 2024.

\bibitem{ref6}
E. Bourtsoulatze, D. Burth Kurka, and D. G\"{u}nd\"{u}z, ``Deep joint source-channel coding for wireless image transmission,'' \textit{IEEE Trans. Cogn. Commun. Netw.}, vol.~5, no.~3, pp.~567--579, Sep. 2019.

\bibitem{ref7}
A. Dosovitskiy \textit{et al.}, ``An image is worth $16\times16$ words: Transformers for image recognition at scale,'' in \textit{Proc. Int. Conf. Learn. Represent. (ICLR)}, 2021.

\bibitem{ref8}
Z. Liu \textit{et al.}, ``Swin transformer: Hierarchical vision transformer using shifted windows,'' in \textit{Proc. IEEE/CVF Int. Conf. Comput. Vis. (ICCV)}, Oct. 2021, pp.~9992--10002.

\bibitem{ref9}
K. Yang, S. Wang, J. Dai, X. Qin, K. Niu, and P. Zhang, ``SwinJSCC: Taming Swin transformer for deep joint source-channel coding,'' \textit{IEEE Trans. Cogn. Commun. Netw.}, vol.~11, no.~1, pp.~90--104, Feb. 2025.

\bibitem{ref10}
T. Wu, Z. Chen, M. Tao, Y. Sun, X. Xu, W. Zhang, and P. Zhang, ``MambaJSCC: Adaptive deep joint source-channel coding with generalized state space model,'' \textit{IEEE Trans. Wireless Commun.}, vol.~25, pp.~9264--9279, 2026, doi:~10.1109/TWC.2025.3643835.

\bibitem{ref11}
M. Zhang, H. Wu, G. Zhu, R. Jin, X. Chen, and D. G\"{u}nd\"{u}z, ``Semantics-guided diffusion for deep joint source-channel coding in wireless image transmission,'' \textit{IEEE Trans. Wireless Commun.}, early access, 2025.

\bibitem{ref12}
N. Omi, S. Kojima, and C.-J. Ahn, ``VAE-GAN-based semantic communication for high-quality image transmission,'' \textit{IEEE Trans. Wireless Commun.}, vol.~25, pp.~9799--9813, 2026.

\bibitem{ref13}
M. Ye, K. Cai, C. Pan, Z. Mei, W. Yang, and C. Li, ``U-Net-based generative joint source-channel coding for wireless image transmission,'' arXiv:2602.22691, 2026.

\bibitem{ref14}
S. Tang and Q. Yang, ``OSD-JSCC: Neural joint source-channel coding with one-step diffusion,'' arXiv:2611.06437, 2026.

\bibitem{ref15}
A. Gu, K. Goel, and C. R\'{e}, ``Efficiently modeling long sequences with structured state spaces,'' in \textit{Proc. Int. Conf. Learn. Represent. (ICLR)}, 2022.

\bibitem{ref16}
A. Gu and T. Dao, ``Mamba: Linear-time sequence modeling with selective state spaces,'' arXiv:2312.00752, 2023.

\bibitem{ref17}
A. Behrouz, M. Razaviyayn, P. Zhong, and V. Mirrokni, ``Nested learning: The illusion of deep learning architectures,'' in \textit{Proc. Adv. Neural Inf. Process. Syst. (NeurIPS)}, 2025, pp.~52459--52493.

\bibitem{ref18}
G. Aldoboni, L. Nassar, F. Karray, and R. Alshamsi, ``NL-MambaXCT: Self-supervised nested-learning Mamba for Nomex honeycomb X-ray CT defect classification,'' arXiv:2605.27454, 2026.

\bibitem{ref19}
H. Chen, X. Liu, Y. Gao, Y. Fan, B. Wang, Y. Chu, Y. Lin, and X. Hu, ``NestedKV: Nested memory routing for long-context KV cache compression,'' in \textit{Proc. Conf. Empirical Methods Natural Lang. Process. (EMNLP)}, 2026.

\bibitem{ref20}
Z. Bettouche, K. Ali, A. Fischer, and A. Kassler, ``Spatial PDE-aware selective state-space with nested memory for mobile traffic grid forecasting,'' arXiv:2603.12353, 2026.

\bibitem{ref21}
S. Peng, T. Zhang, T. Fu, W. Zhao, H. Zhang, J. Zhao, M. Wu, P. Jiang, X. Zhu, C. Zhao, and Z. Lei, ``VisionHOPE: Visual backbones as self-modifying learning systems,'' arXiv:2609.33325, 2026.

\bibitem{ref22}
J. Xu, B. Ai, W. Chen, A. Yang, P. Sun, and M. Rodrigues, ``Wireless image transmission using deep source channel coding with attention modules,'' \textit{IEEE Trans. Circuits Syst. Video Technol.}, vol.~32, no.~4, pp.~2315--2328, Apr. 2022.

\bibitem{ref23}
S. Xie \textit{et al.}, ``Deep learning-based adaptive joint source-channel coding using hypernetworks,'' in \textit{Proc. IEEE Int. Medit. Conf. Commun. Netw. (MeditCom)}, Jul. 2024, pp.~191--196.

\bibitem{ref24}
Z. Lyu, G. Zhu, J. Xu, B. Ai, and S. Cui, ``Semantic communications for image recovery and classification via deep joint source and channel coding,'' \textit{IEEE Trans. Wireless Commun.}, vol.~23, no.~8, pp.~8388--8404, Aug. 2024.

\bibitem{ref25}
W. Tong \textit{et al.}, ``Multi-user semantic fusion for semantic communications over degraded broadcast channels,'' \textit{China Commun.}, vol.~21, no.~10, pp.~1--15, Oct. 2024.

\bibitem{ref26}
Y. Liu, J. Fan, H. Sun, and J. Luo, ``DecompJSCC: Joint source-channel coding with decoupled SNR and rate adaptation,'' arXiv:2611.18379, 2026.

\bibitem{ref27}
M. Xu, C.-T. Lam, Y. Liang, B. Ng, H. Lai, B. Liu, X. Yuan, and S.-K. Im, ``SADJSCC: Semantic-aware DJSCC with attribute fidelity evaluation for channel-adaptive image transmission,'' \textit{IEEE Trans. Cogn. Commun. Netw.}, early access, 2026.

\bibitem{ref28}
L. Teng, S. Fan, C. Dong, H. Liang, X. Xu, and P. Zhang, ``MamVSC: CSI-guided semantic Mamba for extreme-robust video semantic communication,'' arXiv:2607.07293, 2026.

\bibitem{ref29}
Z. Liu, P. Luo, X. Wang, and X. Tang, ``Deep learning face attributes in the wild,'' in \textit{Proc. IEEE Int. Conf. Comput. Vis. (ICCV)}, Dec. 2015, pp.~3730--3738.

\bibitem{ref30}
Z. Wang, E. P. Simoncelli, and A. C. Bovik, ``Multiscale structural similarity for image quality assessment,'' in \textit{Proc. 37th Asilomar Conf. Signals, Syst. Comput.}, vol.~2, Nov. 2003, pp.~1398--1402.

\bibitem{ref31}
R. Zhang, P. Isola, A. A. Efros, E. Shechtman, and O. Wang, ``The unreasonable effectiveness of deep features as a perceptual metric,'' in \textit{Proc. IEEE/CVF Conf. Comput. Vis. Pattern Recognit. (CVPR)}, Jun. 2018, pp.~586--595.

\bibitem{ref32}
A. Hatamizadeh and J. Kautz, ``MambaVision: A hybrid Mamba-Transformer vision backbone,'' in \textit{Proc. IEEE/CVF Conf. Comput. Vis. Pattern Recognit. (CVPR)}, Jun. 2025, pp.~25261--25270.

\bibitem{ref33}
L. Zhu, B. Liao, Q. Zhang, X. Wang, W. Liu, and X. Wang, ``Vision Mamba: Efficient visual representation learning with bidirectional state space model,'' in \textit{Proc. 41st Int. Conf. Mach. Learn. (ICML)}, vol.~235, 2024, pp.~62429--62442.

\bibitem{ref34}
Q. Kong, Y. Xiao, Y. Shen, and C. Wang, ``Vision-TTT: Efficient and expressive visual representation learning with test-time training,'' arXiv:2603.00518, 2026.

\end{thebibliography}
\end{document}